# Arbitrated quantum digital signature based on a secret sharing protocol

*Hristo Tonchev*[1], *Petar Danev*[1]

[1] *Institute for Nuclear Research and Nuclear Energy, Bulgarian Academy of Sciences,72 Tzarigradsko Chaussée, 1784 Sofia, Bulgaria*

*Emails: htonchev@inrne.bas.bg pdanev@inrne.bas.bg*

**Abstract:** In this work we propose a new quantum digital signature protocol based on the quantum secret sharing protocol and Grover’s search. We describe the protocol in detail and analyze its security against disavowal and forgery attacks. Our analytical and numerical calculations show that the protocol is secure against both types of attacks for sufficiently long keys.

## 1. Introduction:

Cryptography studies the ways for protecting information against unauthorized access, modification, and tampering, as well as techniques for analyzing and breaking the protection. The security of the classical cryptographic protocols relies on classical information theory and various mathematical principles. Some classical cryptography protocols are unconditionally secure, but the security of others relies on computational problems that are easy to solve in one direction but computationally difficult to reverse. The security of some of the protocols in the second category will be jeopardized by fault-tolerant quantum computers. Examples include cryptographic schemes based on integer factorization [1] and the discrete logarithm problem [1]. In contrast to classical cryptography, the security of quantum cryptography is based on the laws of physics. Quantum effects like superposition, entanglement, interference, in combination with the no-cloning theorem, are used in order to obtain secure protocols.

Three important subfields of cryptography are: secure communication protocols, secret sharing protocols and digital signatures.

The purpose of secure communication protocols is to keep data protected, even when the parties communicate via an open channel that can easily be eavesdropped. Classically this is usually done by using public-key cryptography [2]. It utilizes two keys: the first one is public and used to encrypt the message, while the second key, that is capable of decrypting the message, is kept in secret. Typically, both keys are linked through a one-way function [3]. Examples for such protocols are: The Rivest–Shamir–Adleman [4] - based on the factorization problem and Diffie-Hellman key exchange [5] - based on multiplicative groups and modular arithmetic. The security of both protocols can be compromised by a fault-tolerant quantum computer, the first - by using Shor’s factoring algorithm [1] and the second one - by quantum algorithm for solving discrete logarithms [1]. Post-quantum cryptographic protocols are better protected against quantum attacks. Examples for such communication protocols are - a lattice based protocols [6] [7] and two protocols based on elliptic curves [8] - ECC-CoAP [9] and ECKE [2]. However, quantum search algorithms, such as Grover’s algorithm [10], fixed-point search [11], and quantum walk search [12], can reduce the security of these cryptographic schemes by accelerating exhaustive key search.

Quantum cryptography enables the secure establishment of keys for quantum communication in both symmetric and asymmetric cryptography. Examples for symmetric quantum communication protocols are BB84 [13] that relies on mutually unbiased basses and E91 [14] that is entanglement based. Asymmetric quantum communication protocol include public key cryptographic system [15] and direct communication includes protocols [16]. Both of them are based on discrete quantum walks on circle. Another example is the asymmetric key cryptography scheme based on Grover’s search [17].

Secret sharing protocols (SSPs) [18] are a class of cryptographic protocols that enable a secret to be distributed among multiple participants while preventing any of them to abuse it. This is achieved by dividing the secret into unintelligible parts that are distributed among the participants. The meaningful information can be recovered only when sufficient number of parts are combined. SSPs are used in many places where data security is crucial, like: secure electronic voting [19], secure cloud data storage [20] and secure multiparty computations [21]. The security of classical secret sharing protocols relies on various mathematical principles. Examples for the classical secret sharing protocols are: Shamir’s SSP [22] that relies on Lagrange's interpolating polynomials together with modular arithmetic, Asmuth-Bloom SSP is based on Chinese reminder theorem [23] and Wang’s SSP [24] - based on matrix algebra with Boolean operations.

Examples for quantum secret sharing protocols are the protocol based on quantum Fourier transform [25], the protocol based on quantum teleportation [26], the protocol based on graph state [27], a protocol based on quantum walk [28] and Grover’s search based SSP [29].

Digital signature protocols (DSPs) [30] are also important class of protocols in the modern cryptography. They are required when two (or more) participants have incentive to deceive each other. The honesty of participants is guaranteed, as any neutral party must, at any given moment, be able to verify the ownership of all content within the participants' communication. Meanwhile DSP also needs to ensure security against a party posing as one of the sides. There are different mathematical principles that serve as a core of the classical digital signatures, like for example: the ones based on Hash functions [31] [32], on linear error correcting codes [33], on elliptic curves [34] and those based on lattices [35]. First quantum digital signatures protocol has been introduced in 2001 by Gottesman at. al. [36] and is based on quantum one-way function. Since then, a number of other quantum signatures have also been developed. Examples for such are those based on Grover’s search [37], those based on quantum teleportation [38] and those based on quantum walk [39].

There are three main types of digital signatures [40]: direct, arbitrated and blind. They all have different properties and areas of application. The direct DSP uses asymmetric cryptography. The message can be encrypted only by the sender by using a private key and everyone can open and read the message by using the public key. It is used in software and package updates and blockchain. In the blind signature, a signer cannot read the content of the signed document. It is used when the data is sensitive, such as in digital voting, digital currency and private medical data.

Arbitrated digital signatures are types of digital signatures where the message is signed by an arbiter trusted by both sides. Those signatures are used for financial transactions and commercial contracts.

A key requirement for the security of both classical and quantum key generation is the use of a reliable random number generator, preferably a true random number generator. The use of an unreliable or predictable random number generator can significantly compromise the security of the generated keys [41].

The implementation of such generators can be done easily with quantum computer by constructing the state in computational basis and measuring it in a mutually unbiased basis [42].

In this work, we suggest another quantum digital signature based on quantum secret sharing protocol that utilizes Grover’s iteration. Crucial difference between our and previously suggested digital signature based on Grover’s algorithm [37] is that we use two times more keys and multiple mutually unbiased bases. This ensures the security of the protocol against disavowal and forgery attacks.

The current work is structured as follows: Section 2 presents a short review of Grover’s search algorithm, together with some of his uses in cryptography. In Subsection 2.1., we give a brief description of the Grover’s iteration and algorithm’s circuit in case of one solution. Subsection 2.2 presents a geometric interpretation of the algorithm and explains how to determine the required number of iterations. Subsection 2.3. examines the use of mutually unbiased bases for construction of the algorithm’s initial state. Subsection 2.4 reviews how the Grover’s iteration can be implemented in order to construct quantum secret sharing protocol, together with the required decoy state and security checks for an eavesdropper. The previous digital signature protocol based on Grover’s iteration and the man-in-the-middle attack against it are briefly explained in Subsections 2.5 and 2.6. Our new results are presented in Section 3. In Subsection 3.1, we explain the protocol itself. The security against different attacks are discussed in Subsection 3.2. In Subsection 3.3, we compare the performance of the two types of attacks and give some general remarks. We make a brief summary of our results in the Conclusion (Section 4).

## 2. Grover’s algorithm

Grover’s algorithm (GA) is a probabilistic quantum algorithm that finds $M$ elements, satisfying certain search criteria, in an unordered database consisting of $N$ elements [10]. Despite being one of the first quantum algorithms, it has a number of advantages over the others quantum search algorithms, like quantum random walk search [12] and fixed-point quantum search [11]. Compared to them, it requires a smaller quantum register size and is easy to implement in various systems, including photonic and ion-trap quantum computers. For this reason, the iteration of GA is used as a subroutine in a number of quantum algorithms and cryptographic protocols. In the next few subsections, we will give a brief description of GA, together with some of its applications in cryptography.

## 2.1 General description and circuit

The algorithm uses a single quantum register, with enough qubits to store the searched space. Let the register have n-qubits, so its dimension is $d = 2^n$. The algorithm begins with the register initialized in the following state:

$$|0\rangle_d = |0\rangle_2^{\otimes n} \tag{1}$$

where the subscript on the quantum state vectors denotes their dimension.

A d-dimensional unitary matrix F in which the first column consists of elements with equal moduli [43] is used on the initial state to put it in an equal superposition of all basis states:

$$|\psi_0\rangle_d = F|0\rangle_d = \frac{1}{\sqrt{d}} \sum_{j=0}^{d-1} \lambda_j |j\rangle_d \tag{2}$$

where $|j\rangle_d$ are all basis states and $\lambda_j$ is a phase, $j = 0,1, \ldots, d-1$.

Next, the Grover iteration G should be applied on $|\psi\rangle_d$, a fixed number of times $k_{iter}$. The Grover iteration:

$$G = U_0 O. \tag{3}$$

It consists of the following gates:

1) The oracle operator O is constructed using a function that identifies the solution states and marks them by changing their sign. Mathematically, this can be written as:

$$O = I_d - 2|\beta\rangle_d \langle\beta|_d \tag{4}$$

where $I_d$ is an identity matrix of dimension $d$. $O$ is a Householder reflection operator, that reflects the state $|\psi_0\rangle_d$ against the equal superposition of all solution states $|\beta\rangle_d$.

2) A reflection operator $U_0$ against the algorithm’s initial state:

$$U_0 = I_d - 2|\psi_0\rangle_d \langle\psi_0|_d \tag{5}$$

The quantum circuit of Grover's algorithm is shown in *Fig.1*. Each quantum gate in the figure is colored differently: the measurement operator in gray, the operator used to put the state $|0\rangle_d$ in to equal weight superposition in pink, the oracle in green, the reflection against $|\psi_0\rangle_d$ in teal. The iteration of the Grover’s algorithm $G$ is depicted as yellow rectangle around the $O$ and $U_0$ gates.

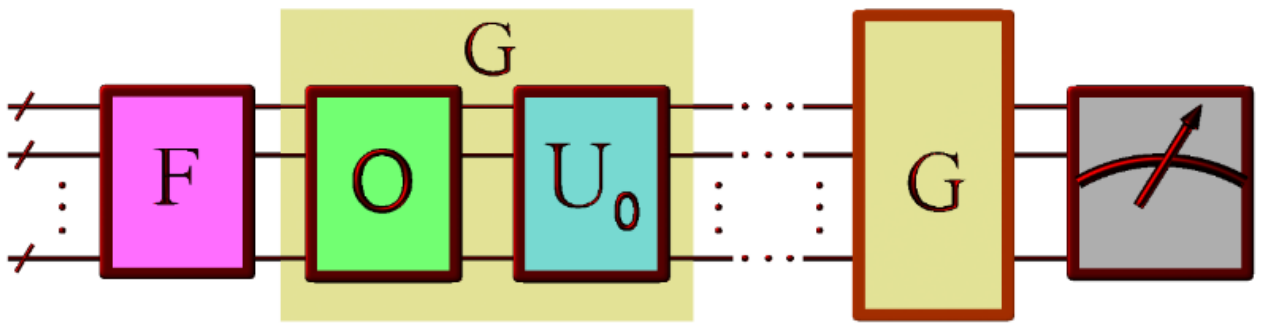

*Fig.1. Quantum circuit of Grover’s search algorithm.*

## 2.2. Geometric interpretation and required number of iterations

Both reflections ($O$ and $U_0$) together give rotation in the space spawned by the superpositions of all solution states $|\beta\rangle_d$ and all non-solution states $|\alpha\rangle_d$. In case of one solution $|\alpha\rangle_d$ and $|\beta\rangle_d$ are:

$$|\alpha\rangle_d = \frac{1}{\sqrt{d-1}} \sum_{n_j \neq m}^{d-1} |n_j\rangle_d \tag{6}$$

$$|\beta\rangle_d = |m\rangle_d \tag{7}$$

The initial state, expressed in the basis formed by $|\alpha\rangle_d$ and $|\beta\rangle_d$ is:

$$G|\psi_0\rangle_d = cos(\frac{\Theta}{2})|\alpha\rangle_d + sin(\frac{\Theta}{2})|\beta\rangle_d \tag{8}$$

where the angle $\Theta$ is:

$$\Theta = 2arcsin(\sqrt{1/d}) \tag{9}$$

After $k$ iterations, the register’s state is:

$$G^k|\psi_0\rangle_d = cos(\frac{2k+1}{2}\Theta)|\alpha\rangle_d + sin(\frac{2k+1}{2}\Theta)|\beta\rangle_d \tag{10}$$

From here, the required number of iterations to find solution is the smallest integer that satisfies $\Theta > \pi/2$:

$$k_{iter} = \frac{1}{4}(-2 + \frac{\pi}{arcsin(\sqrt{1/d})}) \tag{11}$$

Because the probability to obtain solution is a periodic function of the number of iterations, after $G$ is applied exactly $k_{iter}$ times, a measurement on the register have to be made. If more or fewer than the necessary number of iterations are done, this probability decreases. In the general case the probability to obtain solution is less than one. If the algorithm returns a wrong result, it must be repeated.

However, there is one case when the algorithm is deterministic. It is achieved when $d = 4$. In this case we have $k_{iter} = 1$ and $\Theta = 0.5\pi$. This means that the algorithm also requires only one iteration.

## 2.3. Grover’s algorithm and mutually unbiased bases

One way to construct the unitary matrix $\mathrm{F}$ in Eq. (2), is by using mutually unbiased bases. Two bases of a quantum system are mutually unbiased if measuring any basis state of one basis with respect to the other basis reveals no information about that state, and vice versa [44]. In case of one qubit (two-dimensional state), there are three mutually unbiased bases:

$$|0\rangle_2 \qquad\qquad |1\rangle_2 \tag{12}$$

$$|+\rangle_2 = (|0\rangle_2 + |1\rangle_2)/\sqrt{2} \qquad\qquad |-\rangle_2 = (|0\rangle_2 - |1\rangle_2)/\sqrt{2} \tag{13}$$

$$|+i\rangle_2 = (|0\rangle_2 + i|1\rangle_2)/\sqrt{2} \qquad\qquad |-i\rangle_2 = (|0\rangle_2 - i|1\rangle_2)/\sqrt{2} \tag{14}$$

Often those bases are represented as matrices, whose columns are the basis vectors of the corresponding bases. For the sake of simplicity, we will also use these notations:

$$\{I_2, H_2, \Gamma_2\} = \left\{\begin{pmatrix} 1 & 0 \\ 0 & 1 \end{pmatrix}, \frac{1}{\sqrt{2}}\begin{pmatrix} 1 & 1 \\ 1 & -1 \end{pmatrix}, \frac{1}{\sqrt{2}}\begin{pmatrix} 1 & 1 \\ i & -i \end{pmatrix}\right\} \tag{15}$$

The state $|0\rangle_d$ of the register means that the state of each qubit is $|0\rangle_2$. It is state in basis $I_2$. An equal superposition can be obtained by applying of the operators $H_2$ or $\Gamma_2$ on each qubit (it is not necessarily to use the same for every qubit).

By using Grover’s algorithm and mutually unbiased bases, a quantum secret sharing protocol can be constructed. We will give a brief description of the protocol in the next subsection.

## 2.4. Quantum secret sharing protocol based on Grover’s search

Secret sharing protocols study the problem of distributing information through unreliable participants. Any share gives no information by itself, and the only way the information to be recovered is through combining enough participants’ shares. Grover’s algorithm can be used to construct a secret sharing protocol that encrypts classical information for two [29] or more [45] participants. In order for this protocol to be secure, it is required that at least one of the participants to be honest.

The description of the protocol for two participants is explained briefly in this subsection. For simplicity we will call the distributor Dan and the participants Alice and Bob. The steps of the protocol are as follows:

To encode the secret message (the number $M$), Dan converts it in binary $M_{(2)}$. If the number of digits is not an even number, he prepends a zero to the digits of the number. The resulted number is divided into chunks of two digits.

$$M \rightarrow M_{(2)} \rightarrow \{M_1, M_2, \ldots, M_D\}$$

Based on the binary representation, Dan represent the bits of each group as a tensor product of qubits.

$$M_j = 2\,m_{j,1} + m_{j,0} \implies |M_j\rangle_4 = |m_{j,1}\rangle_2 \otimes |m_{j,0}\rangle_2 \tag{16}$$

where $m_{j,1}, m_{j,0} \in \{0,1\}$.

As an example, let the secret is the number $M = 88$, with binary representation $M_{(2)} = 1011000$. The binary string contains odd number of digits, so Dan prepends 0 and divide $M$ into chunks $M_{(2)} \to \{01,01,10,00\}$ and constructs the qubit states as follows:

$$\begin{aligned}
M_1 = 01 \quad &\implies \quad |M_1\rangle_4 = |0\rangle_2 \otimes |1\rangle_2 = |1\rangle_4 \\
M_2 = 01 \quad &\implies \quad |M_2\rangle_4 = |0\rangle_2 \otimes |1\rangle_2 = |1\rangle_4 \\
M_3 = 10 \quad &\implies \quad |M_3\rangle_4 = |1\rangle_2 \otimes |0\rangle_2 = |2\rangle_4 \\
M_4 = 00 \quad &\implies \quad |M_4\rangle_4 = |0\rangle_2 \otimes |0\rangle_2 = |0\rangle_4
\end{aligned} \tag{17}$$

For each group of two qubits, $M_j$ Dan applies the following procedure:

1) Dan constructs Grover’s algorithm initial state, by randomly selecting the initial state of each qubit in the register ($|S_A\rangle_2$ and $|S_B\rangle_2$). The options are $|+\rangle$, $|-\rangle$, $|+i\rangle$ and $|-i\rangle$. He keeps his choice of initial state a secret.

$$|S_j\rangle_4 = |S_A\rangle_2 \otimes |S_B\rangle_2 \tag{18}$$

There are 16 such possible initial states. An example for one of those initial states is $|S\rangle_4 = |-\rangle_2 \otimes |-i\rangle_2$.

2) By using $|M_j\rangle_4$, a Householder reflection operator is constructed:

$$U_{M,j} = I_4 - 2|M_j\rangle_4\langle M_j|_4 \tag{19}$$

The message is encrypted into state $|X_j\rangle_4$, by applying the operator $U_{M,j}$ on the initial state:

$$|X_j\rangle_4 = U_{M,j}|S_j\rangle_4 \tag{20}$$

The first and second qubits of $|X_j\rangle_4$ are separated and sent to Alice and to Bob respectively. The participants receive their qubits and store them without measuring their states. In the meantime, they must notify Dan of their receipt via an open, classical channel. If any of the participants has not received a qubit (or lies about not receiving a qubit), the protocol terminates.

Some decoy states are prepared in $I_2$ basis. This will allow an honest participant to detect the presence of an eavesdropping. Additionally, decoy states in $H_2$ and $\Gamma_2$ could also be used. With their help, detection of an eavesdropper can be implemented.

Next, the honest participant will use an open classic channel to notify Dan. The dealer himself will terminate the procedure if there is any indication that security has been breached. After Dan is sure that everyone has received his respective qubit, Dan uses an open classical channel to tells the participants their initial states.

After Alice and Bob know their initial states, they construct the following operator:

$$U_{S,j} = I_4 - 2|S_j\rangle_4\langle S_j|_4 \tag{21}$$

Next, the participants must combine their qubits, and use $U_S$ to obtain the secret:

$$|M_j\rangle_4 = U_{S,j}|X_j\rangle_4 \tag{22}$$

The initial state, together with the sequence of operators $U_{M,j}$ and $U_{S,j}$ form one Grover’s iteration. In case of register size 4, Grover’s algorithm is deterministic and requires just one iteration. This means that Allice and Bob can obtain the secret with certainty.

The entire procedure for encoding and decoding the message is shown in *Fig.2.* Each quantum gate in the figure is shown in different color: encryption operator $U_{M,j}$ is in light green, decoding operator $U_{S,j}$ is in light cyan, measurement operator is in gray, shares are colored in orange. Initial state, encoded message state and decoded secret are showed as purple colored dashed arrows.

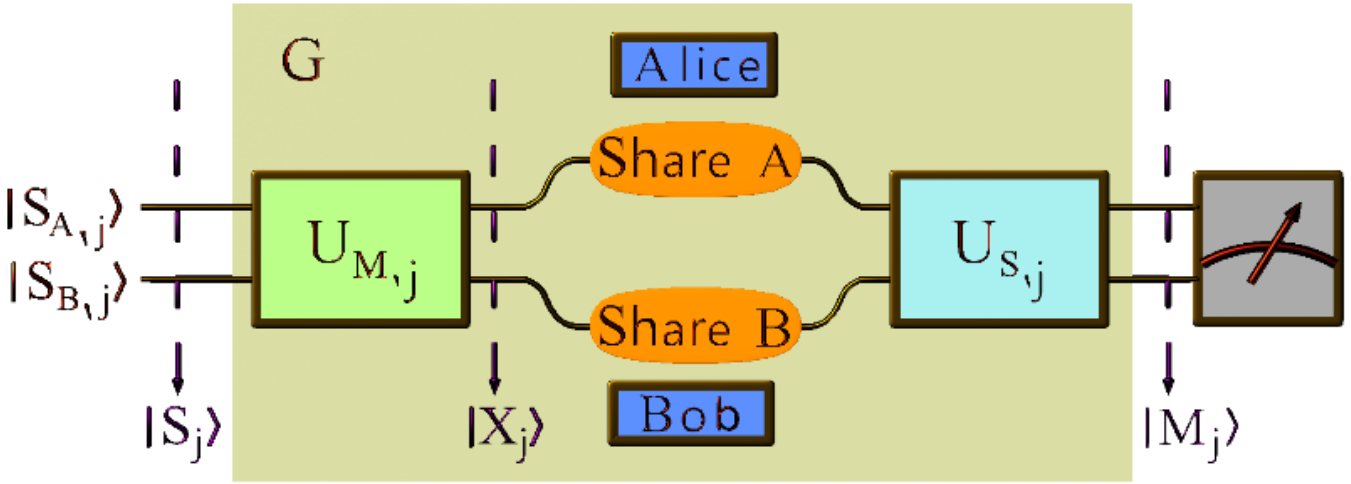

*Fig.2. Schematic of quantum secret sharing protocol based on Grover’s iteration in case of one distributor and two participants.*

Next, Dan, Alice, and Bob repeat the same procedure for each of remaining qubit pairs in $\{M_1, M_2, \ldots, M_D\}$.

If the eavesdropper Eva intercepts at least one of the qubits in the group, then the participant who did not receive a qubit will notify Dan. For his part, Dan will immediately terminate the protocol, and Eve will be forced to guess the initial states of the two qubits. Let’s denote her guess as $|S'_A\rangle_2$ and $|S'_B\rangle_2$. Her assumed initial state will be $|S'_j\rangle_4$. She uses it to construct her assumption for $U_{S,j}$, that will be denoted by $U'_{S,j}$.

$$|S'_j\rangle_4 = |S'_A\rangle_2 \otimes |S'_B\rangle_2 \tag{23}$$

$$U'_{S,j} = I_4 - 2|S'_j\rangle_4\langle S'_j|_4 \tag{24}$$

$$|M'_j\rangle_4 = U'_S|X_j\rangle_4 \tag{25}$$

In ordered to find the secret $M_j$, Eve needs $\langle M'_j|M_j\rangle_4 = 1$ to be fulfilled. The probability $P_M$ for the above equality to be true depends on the number of wrongly guessed initial states. The derivation of the analytical formula, how each type of error decreases the probability to find the secret, can be seen in [45]. Here we will use only the result:

$$P_M(S,S') = |\langle S'|S\rangle_4|^2 = |\langle S'_A|S_A\rangle_2|^2 |\langle S'_B|S_B\rangle_2|^2 \tag{26}$$

This means that each wrongly guessed initial state’s basis decreases the probability to find $|M_j\rangle_4$ twice. If for any initial state Eve chooses the initial state’s basis correctly but the wrong basis state, the probability that Eve finds $|M_j\rangle_4$ becomes zero. Let $N_M(S,S')$ denotes the total number of combinations for which the probability of finding a solution is $P_M(S,S')$. *Table.1* summarizes the conditions required to achieve particular probability and the corresponding number of combinations leading to this probability.

| № | Condition | $P_M(S,S')$ | $N_M(S,S')$ |
| --- | --- | --- | --- |
| 0 | Both state qubits are in the correct basis and basis state | 1 | 16 |
| 1 | One of the qubits is in the wrong basis, other qubit has a correct basis and basis state | 0.5 | 64 |
| 2 | Both qubits are in the wrong basis | 0.25 | 64 |
| 3 | At least one qubit has the correct basis but wrong basis state | 0 | 112 |

*Table.1.Probability of obtaining the secret in Grover-based secret sharing protocol as a function of the number of mistaken states and the number of combinations that fulfil these conditions respectively.*

Then the overall probability that an eavesdropper will find solution $P_S$ is equal to [45]:

$$P_S = \sum_{\{M\}} \frac{P_M(S,S')N_M(S,S')}{256} = 0.25 = P_G \tag{27}$$

This means that the probability $P_S$ that Eve will find the secret $M_j$, by intercepting the state $|X_j\rangle_4$ and trying to guess the initial states is the same as the probability if she just tries to randomly guess the secret $P_G$.

*Fig.3.* shows, the numerical simulations of the probability to find solution depending on the true $S$ (shown on the rows) and assumed $S'$ (shown on the columns) initial state. The colors correspond to $P_M$. The red, green, blue and purple correspond to 1, 0.5, 0.25 and 0 respectively.

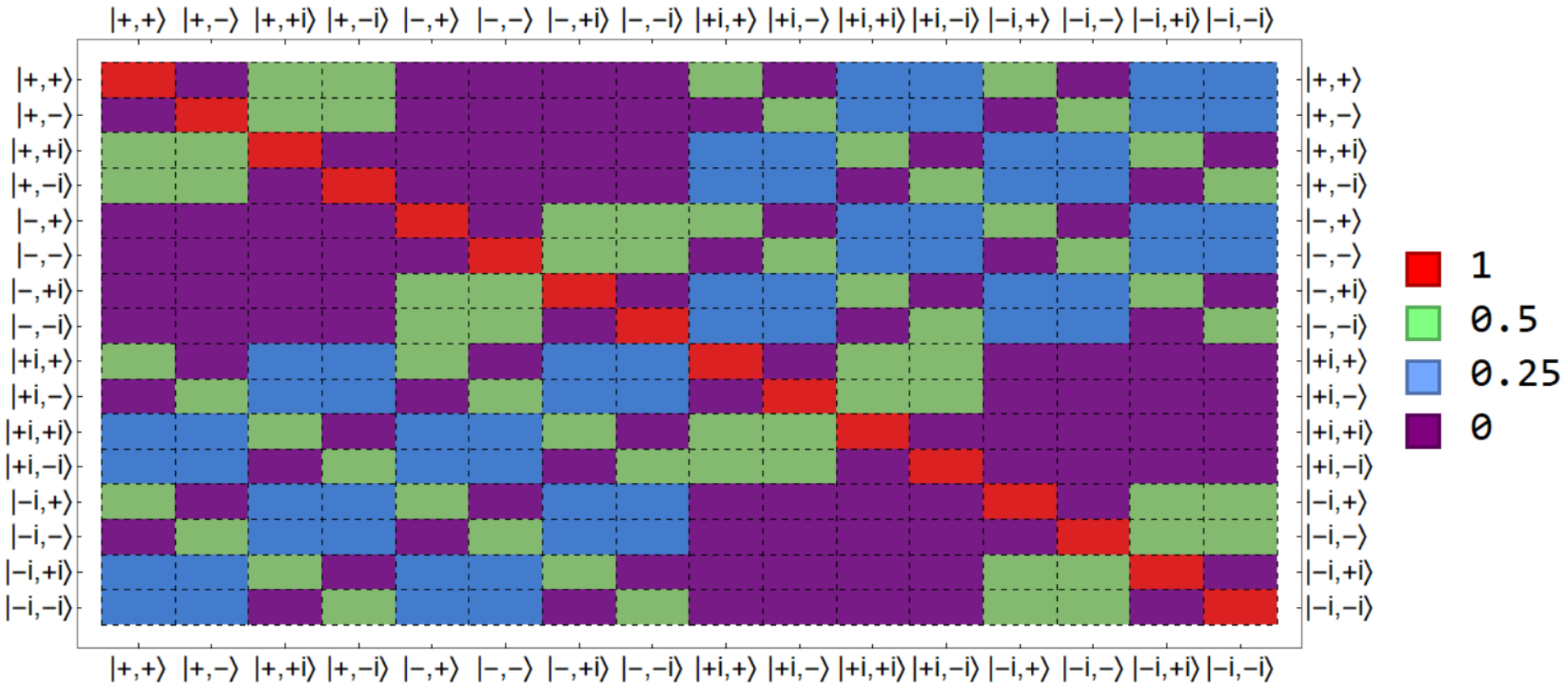

*Fig.3. Schematic of quantum secret sharing protocol based on Grover’s iteration in case of one distributor and two participants.*

## 2.5 A quantum digital signature protocol based on Grover’s search

A digital signature is a scheme for verifying the authenticity of digital messages, in a way that allows any recipient to know who the sender of the message is. The scheme must prevent the signatory from disavowing either the signature or the signed message. The signed message must be protected against forgery (of both the message itself and the signature) by the recipient or an external attacker. All quantum digital signatures must contain quantum parts in a way that ensures scheme’s security.

The security of Grover’s based quantum signature proposed in [37] is based on entangled states and mutually unbiased bases. Here, we will briefly describe the steps of the protocol.

For simplicity we will call the participants as following: the one who signs the contract is Alice, the receiver of the signed message is Bob and the trusted immediator is Tim.

1) Alice announces the message, an integer number M, she wants to send to Bob, on a public board. Then, for herself she converts M into binary and divides the message into two-bit chunks.

$$M \rightarrow M_{(2)} \rightarrow \{M_1, M_2, \ldots, M_D\} \tag{28}$$

As an example, a message $M = 18$, has binary representation $M_{(2)} = 10010$. The binary string contains odd number of digits, so Allice prepends 0 and divide $M$ into 2-bit chunks $M_{(2)} \rightarrow \{M_1, M_2, M_3\} = \{01,00,10\}$.

The protocol can be divided in two communication parts, the first one is between Alice and Tim, and the second one is between Tim and Bob. Each of those parts contains three phases: preparation, signature, and verification. Here, we describe the components of the protocol and their respective phases and give a scheme of the protocol in Fig.4. The following two protocol components must be executed separately for each chunk.

2) Communication stage between Alice and Tim:

2.1) Preparation phase:

Alice and Tim generate a secure key $K_{AT}$ by using secure QKD protocol like the ones suggested in [13], [14] or [16]. A different key must be generated for each message chunk j. Both the message M and the key $K_{AT}$ must be of the same length. By using $K_{AT}$, Allice constructs the two-qubit state $|K_{AT}\rangle_4$.

$$K_{AT} = 2\,k_{AT,1} + k_{AT,0} \implies |K_{AT}\rangle_4 = |k_{AT,1}\rangle_2 \otimes |k_{AT,0}\rangle_2 \tag{29}$$

As an example, if $K_{AT} = 01$, the state is $|K_{AT}\rangle_4 = |01\rangle_4$.

Alice uses the state to construct the operator:

$$U_{AT} = I_4 - 2|K_{AT}\rangle_4\langle K_{AT}|_4 \tag{30}$$

2.2) Signature phase:

Alice utilizes the message chunks to construct qubits in basis $H_2$:

$$\begin{aligned} M_j = 2\,m_{j,1} + m_{j,0} &\implies (H_2 \otimes H_2)|M_j\rangle_4 = (H_2 \otimes H_2)|2\,m_{j,1} + m_{j,0}\rangle_4 \\ &= (H_2|m_{j.1}\rangle_2) \otimes (H_2|m_{j,0}\rangle_2) = |\mu_j\rangle_4 \end{aligned} \tag{31}$$

where $m_{j,1}, m_{j,0} \in \{0,1\}$.

As an example, for $M_3 = 10$, Alice construct the qubit states $|\mu_3\rangle_4 = |-,+\rangle_4$.

Then she uses the operator $U_{AT}$ on the message, and sends the result $|Z_{AT}\rangle_4$ to Tim.

$$|Z_{AT}\rangle_4 = U_{AT}|\mu_j\rangle_4 \tag{32}$$

2.3) Next, Alice and Tim perform a security check, described in [46], based on EPR pair (or Bell states) qubits and Pauli operators.

For convenience, here we will give both the Pauli matrices and RMP pair states:

$$\begin{aligned} \sigma_x &= \begin{pmatrix} 0 & 1 \\ 1 & 0 \end{pmatrix} & \sigma_z &= \begin{pmatrix} 1 & 0 \\ 0 & -1 \end{pmatrix} \\ \sigma_y &= \begin{pmatrix} 0 & -i \\ i & 0 \end{pmatrix} & \sigma_0 &= \begin{pmatrix} 1 & 0 \\ 0 & 1 \end{pmatrix} \end{aligned} \tag{33}$$

$$\begin{aligned} |\gamma_1\rangle_4 &= (|00\rangle_4 + |11\rangle_4)/\sqrt{2} & |\gamma_2\rangle_4 &= (|00\rangle_4 - |11\rangle_4)/\sqrt{2} \\ |\gamma_3\rangle_4 &= (|01\rangle_4 + |10\rangle_4)/\sqrt{2} & |\gamma_4\rangle_4 &= (|01\rangle_4 - |10\rangle_4)/\sqrt{2} \end{aligned} \tag{34}$$

Alice constructs decoy EPR pair qubits states $|\gamma\rangle_4 \in \{|\gamma_1\rangle_4, |\gamma_2\rangle_4, |\gamma_3\rangle_4, |\gamma_4\rangle_4\}$. Together with the first sequence of qubits in $|Z_{AT}\rangle_4$, Alice also sends to Tim at random locations one qubit from each EPR pair.

After she sends all qubits, she tells Tim the locations of half of the decoy qubits. Tim measure each of those qubits in randomly chosen basis $H_2$ or $I_2$. He sends to Alice both the basis and the outcomes of his measurements for each decoy qubit. Allice measures in the same basis the qubits that she keeps from each of those pairs. If the error rate is sufficiently small, they conclude that there is no eavesdropper and continue with the protocol.

Alice applies on one of each pair of the remaining decoy qubits a randomly chosen Pauli operator ($\sigma_x$, $\sigma_y$, $\sigma_z$ or $\sigma_0$). She sends to Tim the positions of other qubits in each pair, together with the Pauli operators used on those qubits. Tim measures his qubits and if the error rate is sufficiently small, confirms the security of the communication channel.

2.4) Verification phase:

In order to complete the Grover’s iteration, Tim constructs the operator:

$$U_\mu = I_4 - 2|\mu_j\rangle_4\langle\mu_j|_4 \tag{35}$$

and applies it on the state received from Alice:

$$|K_{AT}\rangle_4 = U_\mu U_{AT}|\mu_j\rangle_4 \tag{36}$$

He checks if the obtained state $|K_{AT}\rangle_4$ matches the Alice’s key. If it does, he confirms that Alice is a legitimate signer.

3) Communication stage between Bob and Tim. The communication steps are the same as those between Alice and Tim, therefore, we summarize them briefly below.

3.1) Preparation phase:

Bob and Tim generate a secure key $K_{BT}$ by using secure QKD protocol, in the same way as described in 2.1). Tim uses the key to construct the operator $U_{BT}$.

$$U_{BT} = I_4 - 2|K_{BT}\rangle_4\langle K_{BT}|_4 \tag{37}$$

3.2) Signature phase:

Tim constructs $|\mu_j\rangle_4$ and then $|Z_{BT}\rangle_4$ in the same way as described in 3.2). Tim sends $|Z_{BT}\rangle_4$ to Bob.

$$|Z_{BT}\rangle_4 = U_{BT}|\mu_j\rangle_4 \tag{38}$$

3.3) Tim construct decoy EPR pair qubits states. Bob and Tim use them to implement the same security check as described in 2.3).

3.4) Verification phase:

By using $M_j$, announced on the public board, Bob constructs the operator $U_\mu$, and use it to complete the Grover iteration. The resulted state is:

$$U_\mu|Z_{BT}\rangle_4 = U_\mu U_{BT}|\mu_j\rangle_4 = |K_{BT}\rangle_4 \tag{39}$$

Bob checks if the state at the end of the Grover’s algorithm $|K_{BT}\rangle_4$ matches his key. If they do, he confirms that Tim is a legitimate signer.

The scheme of the whole protocol can be seen on Fig.4.

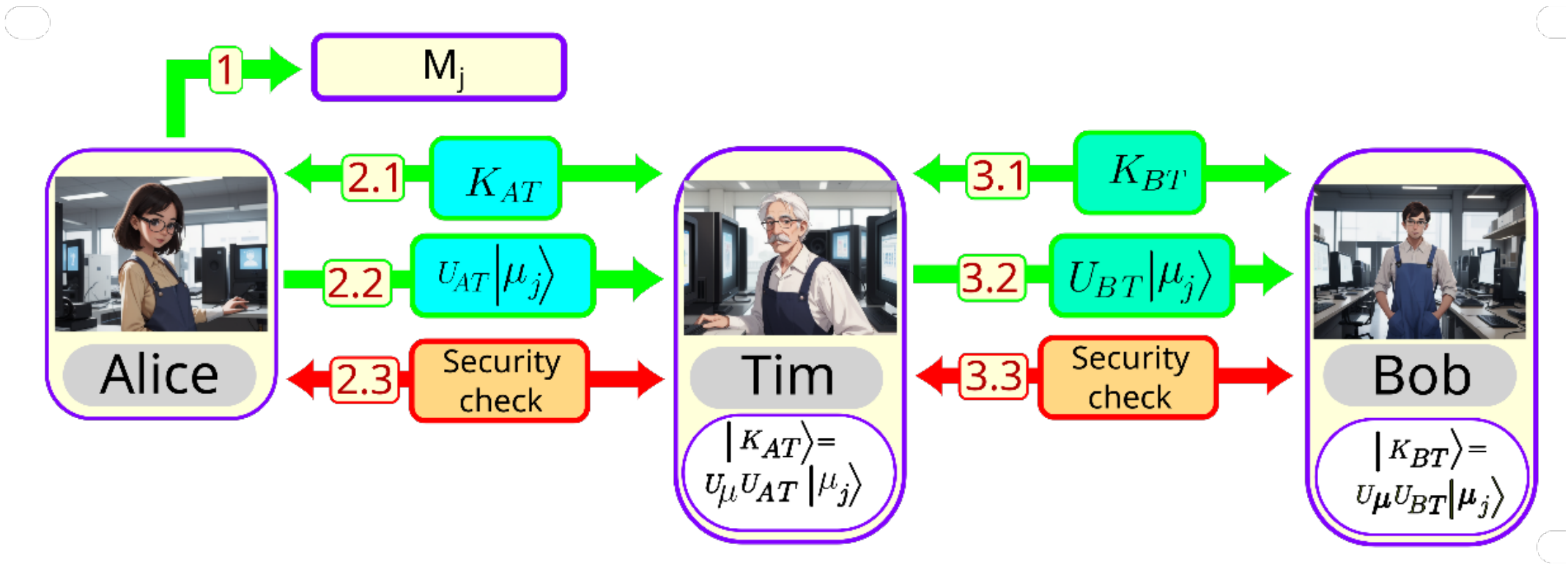

*Fig.4. The proposed in* [37] *QDS protocol based on GS.*

## 2.6. A Man-in-the-Middle attack against the quantum digital signature protocol

In order a signature to be secure, the message authentication, message integrity, and non-repudiation should be guaranteed [48]. In [38] authors show a men-in-the-middle attack that is able to compromise the security of the protocol proposed in [37]. This is done through fully rerouting quantum channel trough the eavesdropper after the key between two of the participants is established. Both communication parts – between Alice and Tim and between Tim and Bob can be compromised in this way.

Let there is another agent Eve that wants to obtain the key shared between Alice and Tim and want to use it to impersonate Alice in the communication with Tim. She can do so by following the attack procedure described in [38] against the proposed protocol. The attack consists of three stages: the first involves communication between Alice and Eve, the second between Eve and Tim, and the third between Tim and Bob. The steps involved in each stage are described below.

1) Stage I: Communication between Alice and Eve:

   1.1) During the signature phase Eve intercepts the first sequence of qubits in $|Z_{AT}\rangle_4$, together with the decoy qubits. Through the communication with Allice, Eve obtains the location of the half of decoy qubits

   1.2) Eve measures the decoy qubits in the $I_2$ or $H_2$ basis. Next, Eve impersonates Tim in the communication with Allice, and tells her the measurement bases and outcomes

   1.3) Eve intercepts the second sequence of qubits that Allice sends to Tim together with the positions of selected qubits and the unitary operations applied on them

   1.4) Eve uses the message M posted on the public board, to obtain $M_j$ and to construct $|\mu_j\rangle_4$ and $U_\mu$ respectively. She obtains the key shared between Alice and Tim by completing the Grover’s iteration: $U_\mu|Z_{AT}\rangle_4 = |K_{AT}\rangle_4$

2) Stage II: Communication between Eve and Tim:

   2.1) Eve impersonates Alice in the communication with Tim and announces her forged message $E$, its chunks $E_j$, the forged message state $|\epsilon_j\rangle_4$ and the operator $U_\epsilon$

$$E_j = 2\, e_{j,1} + e_{j,0} \implies$$
$$(H_2 \otimes H_2)|E_j\rangle_4 = (H_2|e_{j.1}\rangle_2) \otimes (H_2|e_{j,0}\rangle_2) = |\epsilon_j\rangle_4 \tag{40}$$

2.2) By using the stolen key $|K_{AT}\rangle_4$, Eve constructs $U_{AT}$ and send to Tim the forged state:

$$|Z_{ET}\rangle_4 = U_{AT}|\epsilon_j\rangle_4 \tag{41}$$

2.3) Next, Eve and Tim implement the security check of the protocol. In this phase Eve impersonates Alice.

2.4) In the verification phase, Tim will complete the Grover’s iteration by using the Eve’s message on the board $E$.

$$U_\epsilon = I_4 - 2|\epsilon_j\rangle_4\langle\epsilon_j|_4 \tag{42}$$

$$|K_{AT}\rangle_4 = U_\epsilon U_{AT}|\epsilon_j\rangle_4 \tag{43}$$

At the end of the iteration he obtains $|K_{AT}\rangle_4$, so he will accept the forged message.

3) Stage III: Communication between Tim and Bob:

3.1) Here there is no need for Eve to intervene. Bob will accept her forged message by just following the protocol steps during his communication with Tim.

The man-in-the-middle attack on the protocol between Tim and Bob contains the same step. Eve must intervene during the communication between Allice and Tim. During the communication between Bob and Tim, she steals the Tim’s key and impersonates Tim in the communication with Bob. The scheme of the attack is shown on *Fig.5*. The top and bottom panels show the cases when Eve attack the communication between Alice and Tim or between Tim and Bob respectively.

The same attack can be also implemented from one of the participants. If Alice attacks the communication between Bob and Tim, she can disavow. Similarly, if Bob attacks the communication between Alice and Tim he can implement forgery.

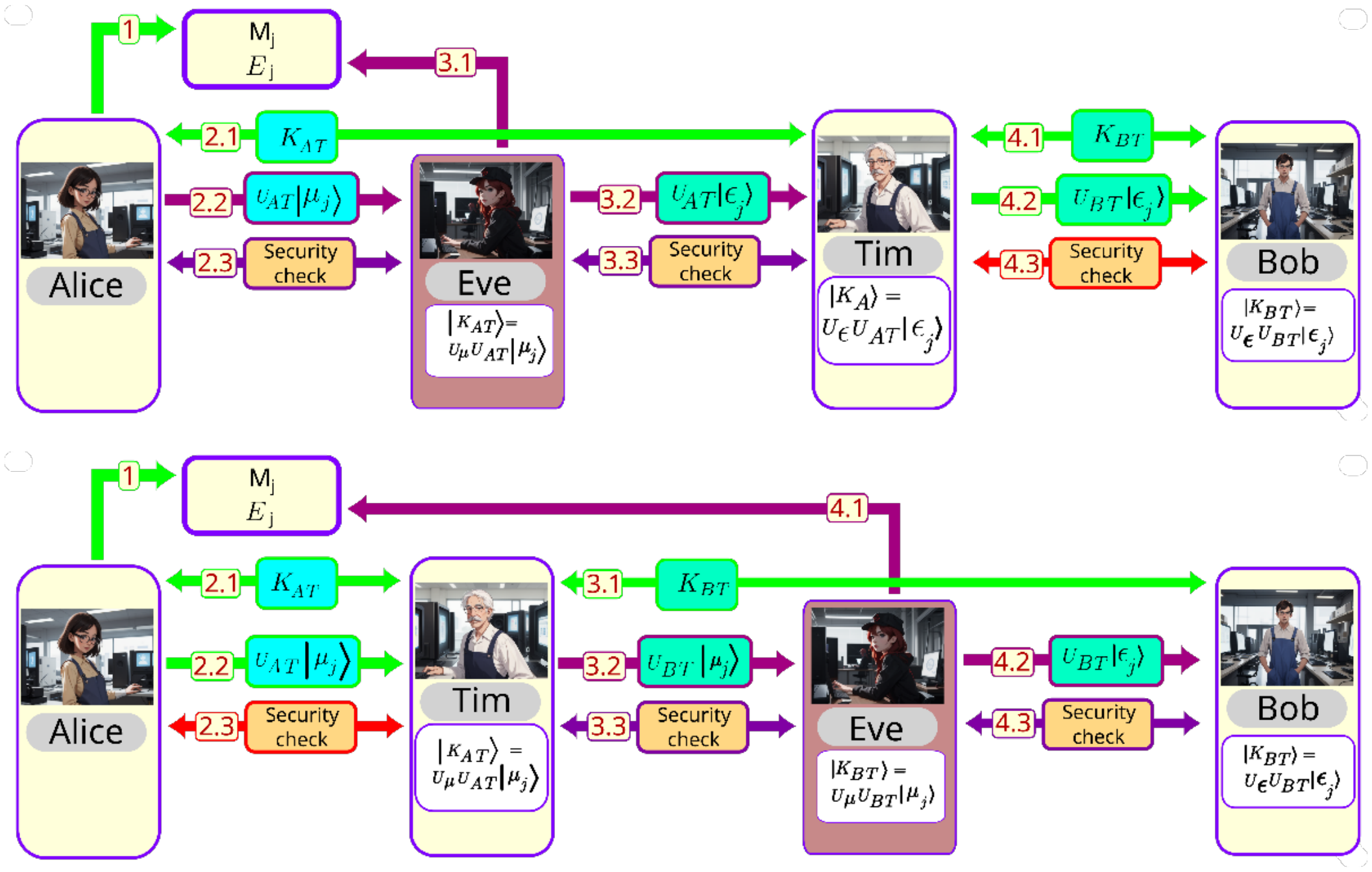

*Fig.5. Man-in-the-Middles attack against QDS protocol based on Grover’s iteration. The top picture corresponds to forgery attack and the bottom one - to disavow attack.*

## 3. New QDS protocol based on Grover search

In this section we explain in detail our quantum digital signature protocol. This protocol is based on the QSS that was proposed in [29] that uses a Grover’s iteration and mutually unbiased bases to implement the QSS. As a result, our protocol has naturally some elements of both QDS proposed in [37] and QSS proposed in [29]. For the sake of clarity, here we will write all scheme steps, even those described in detail for the previous QDS.

First, we present the steps of the protocol. In the second section we analyze the security of the protocol against various attacks.

### 3.1. General description

For the sake of simplicity, we will refer to the participants in the same way as in the previous section: the person signing the contract – Alice, the recipient of the signed message – Bob, and the trusted immediator - Tim. The protocol consists of the following stages:

1) In the preliminary phase of the protocol Alice announces the integer M, that she wants to send to Bob on a public board. Next, she converts the message to binary and divide it into chunks $M_j$. Each of those chunks consists of two bits.

$$M \rightarrow M_{(2)} \rightarrow \{M_1, M_2, \ldots, M_D\} \tag{44}$$

The protocol can be divided in two communication parts: between Alice and Tim, and between Tim and Bob. Each part contains three phases: preparation, signature, and verification. Again, the next two parts of the protocol must be done separately for each chunk.

2) Between Alice and Tim:

2.1) Preparation phase:

Alice and Tim generate two secure keys $K_{AT}$ and $\aleph_{AT}$ for each message chunk. This must be done by using secure QKD protocol, examples for such protocols are the ones suggested in [13], [14] or [16]. Both keys $K_{AT}$ and $\aleph_{AT}$ must have the same length as the message chunk $M_j$.

By using $K_{AT}$, Allice constructs the two-qubit state $|K_{AT}\rangle_4$.

$$K_{AT} = 2\,k_{AT,1} + k_{AT,0} \;\Longrightarrow\; |K_{AT}\rangle_4 = |k_{AT,1}\rangle_2 \otimes |k_{AT,0}\rangle_2 \tag{45}$$

Alice uses the state to construct the operator:

$$U_{AT} = I_4 - 2|K_{AT}\rangle_4 \langle K_{AT}|_4 \tag{46}$$

2.2) Signature phase:

The second key $\aleph_{AT}$, is used to define which basis between $H_2$ or $\Gamma_2$ will be utilized for each qubit of the message chunk. $M_j$ and $\aleph_{AT}$ are defined as:

$$M_j = 2\,m_{j,1} + m_{j,0} \qquad\qquad \aleph_{AT} = 2\,\varkappa_{AT,1} + \varkappa_{AT,0}, \tag{47}$$

where $m_{j,1}, m_{j,0}, \varkappa_{AT,1}, \varkappa_{AT,0} \in \{0,1\}$. Then Alice constructs qubit’s states from the message chunks $M_j$ in the following way:

$$\begin{aligned} &|\mu_{AT}\rangle_4 = ((H_2^{\lfloor \varkappa_{AT,1}-1 \rfloor} \Gamma_2^{\varkappa_{AT,1}}) \otimes (H_2^{\lfloor \varkappa_{AT,0}-1 \rfloor} \Gamma_2^{\varkappa_{AT,0}}))|M_j\rangle_4 = \\ &(H_2^{\lfloor \varkappa_{AT,1}-1 \rfloor} \Gamma_2^{\varkappa_{AT,1}} |m_{j.1}\rangle_2) \otimes (H_2^{\lfloor \varkappa_{AT,0}-1 \rfloor} \Gamma_2^{\varkappa_{AT,0}} |m_{j,0}\rangle_2) \end{aligned} \tag{48}$$

Three examples are:

For $M_3 = 10$ and $\aleph_{AT} = 00$. Alice construct the qubit states $|\mu_{AT}\rangle_4 = |-,+\rangle_4$.

For $M_3 = 10$ and $\aleph_{AT} = 10$. Alice construct the qubit states $|\mu_{AT}\rangle_4 = |-i,+\rangle_4$.

For $M_3 = 10$ and $\aleph_{AT} = 11$. Alice construct the qubit states $|\mu_{AT}\rangle_4 = |-i,+i\rangle_4$.

Alice applies the operator $U_{AT}$ on $|\mu_{AT}\rangle_4$, and sends the result $|Z_{AT}\rangle_4$ to Tim.

$$|Z_{AT}\rangle_4 = U_{AT}|\mu_{AT}\rangle_4 \tag{49}$$

2.3) Security check:

Again, the procedure described in [46], can be implemented. Alice sends to Tim the first sequence of qubits in $|Z_{AT}\rangle_4$. Alongside with them, she also sends EPR pair decoy qubits $|\gamma\rangle_4 \in \{|\gamma_1\rangle_4, |\gamma_2\rangle_4, |\gamma_3\rangle_4, |\gamma_4\rangle_4\}$ at random locations.

After Tim receives those qubits, Alice sends him the locations of half of the decoy qubits. Tim measures each decoy in basis $\sigma_x$ or $\sigma_z$, chosen randomly. He sends to Alice both the basis and the results of the measurement of each decoy qubit. Allice measures those qubits of the pairs that she keeps in the same basis as Tim. If the error rate is sufficiently small, they conclude that there is no eavesdropper and continue with the protocol.

Alice applies on one qubit in each pair of the remaining decoy qubits a randomly chosen operator from $\sigma_x$, $\sigma_y$, $\sigma_z$ or $\sigma_0$. She sends the positions of the remaining qubits from each of those pairs to Tim, together with the Pauli operators used on each decoy qubit. After Tim measures his qubits he confirms the security of the communication channel, only if the error rate is sufficiently small.

2.4) Verification phase:

Tim knows $\aleph_{AT}$ and can check the message on the board. Using these, he can construct the state $|\mu_{AT}\rangle_4$, the operator $U_{\mu at}$ and apply it on $|Z_{AT}\rangle_4$ to complete the Grover’s iteration:

$$U_{\mu at} = I_4 - 2|\mu_{AT}\rangle_4 \langle\mu_{AT}|_4 \tag{50}$$

$$U_{\mu at}\,|Z_{AT}\rangle_4 = U_{\mu at}U_{AT}|\mu_{AT}\rangle_4 = |K_{AT}\rangle_4 \tag{51}$$

If the obtained state $|K_{AT}\rangle_4$ matches the Alice key, he confirms that Alice is a legitimate signer.

3) Communication part between Bob and Tim.

This communication mirrors the one between Alice and Tim. Here we will summarize it:

3.1) Preparation phase:

Bob and Tim generate two secure keys $K_{BT}$ and $\aleph_{BT}$ by using secure QKD protocol, in the same way as described in 2.1). Tim uses the key to construct operator $U_{BT}$.

3.2) Signature phase:

Tim constructs $|\mu_{BT}\rangle_4$ by using $M_j$ and $\aleph_{BT}$. He obtains the state $|Z_{BT}\rangle_4$ in the same way as described in 3.2) and sends it to Bob.

$$|Z_{BT}\rangle_4 = U_{BT}|\mu_{BT}\rangle_4 \tag{52}$$

3.3) Security check:

Tim constructs decoy EPR pair qubits states. Bob and Tim use them to implement the same security check as described in 2.3).

3.4) Verification phase:

Bob constructs an operator $U_{\mu bt}$ by using the key $\aleph_{BT}$ and the message on the public board $M_j$. He applies $U_{\mu bt}$ to complete the Grover iteration. The resulting state is:

$$|K_{BT}\rangle_4 = U_{\mu bt} U_{BT} |\mu_{BT}\rangle_4 \tag{53}$$

Bob checks if the state at the end of the Grover’s algorithm $|K_{BT}\rangle_4$ matches his key. If it does, he confirms that Tim is a legitimate signer.

The scheme of the whole protocol can be seen on Fig.6.

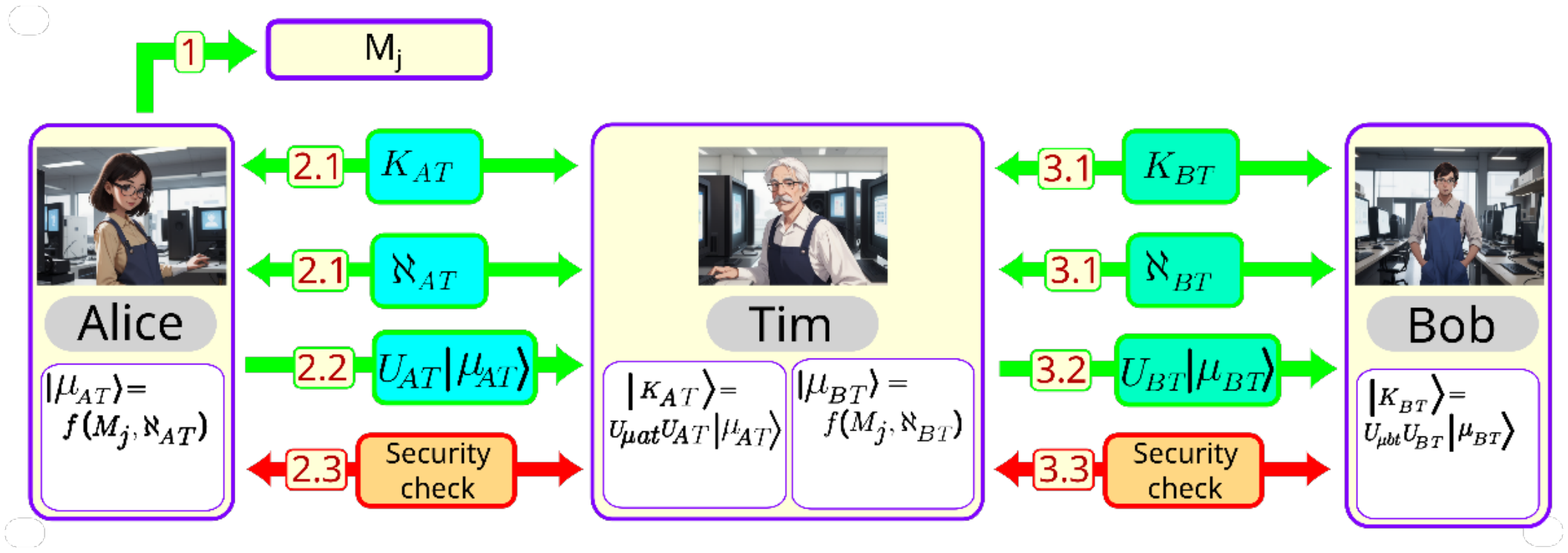

*Fig.6. QDS protocol based on quantum secret sharing protocol that utilizes Grover’s iteration.*

## 3.2. Security of our digital signature protocol

Compared to the old scheme, presented in Section 2.4, our implements additional keys in the communications between Alice and Tim (key $\aleph_{AT}$) and between Tim and Bob (key $\aleph_{BT}$). Those keys are used to determine the bases for each qubit in the corresponding message chunks. The bases used are mutually unbiased, which adds an additional layer of security. All security elements from the old protocol [37] are present in ours as well. Therefore, to demonstrate that our protocol is secure, it is only necessary to examine its security with respect to the attack proposed in [38].

The security of the old protocol is compromised when Eve obtains the key between two of the participants (for example between Alice and Tim). Here, we will analyze the security of our protocol against it:

Let Eve have already intercepted the state $|Z_{AT}\rangle_4$. In order to obtain the key $|K_{AT}\rangle_4$ she needs to finish the Grover’s iteration.

The message vector is written as a product of two of $H_2$ and $\Gamma_2$ basis states:

$$\begin{aligned} &|\mu_j\rangle_4 = |\mu_{j,1}\rangle_2 \otimes |\mu_{j,0}\rangle_2 = \\ &((H_2)^{\lfloor \varkappa_{AT,1}-1 \rfloor} (\Gamma_2^T)^{\varkappa_{AT,1}} |m_{j.1}\rangle_2) \otimes ((H_2)^{\lfloor \varkappa_{AT,0}-1 \rfloor} (\Gamma_2^T)^{\varkappa_{AT,0}} |m_{j,0}\rangle_2) \end{aligned} \tag{54}$$

In order to complete Grover’s iteration, she needs to guess the basis states used to construct $|\mu_j\rangle_4$. She can take $M$ from the public board and obtain its chunks $M_j$. Eve just need to guess the basis, which is used in those chunks determined by the values $\varkappa_{AT,1}$ and $\varkappa_{AT,0}$ of the key $\aleph_{AT}$ utilized in each chunk. Let her guess is $\aleph'_{AT}$ with values $\varkappa'_{AT,1}$ and $\varkappa'_{AT,0}$. Then she uses $M_j$ and $\aleph'_{AT}$ to construct the state:

$$\begin{aligned} &|\mu'_{j}\rangle_4 = |\mu'_{j,1}\rangle_2 \otimes |\mu'_{j,0}\rangle_2 = \\ &((H_2)^{\lfloor \varkappa'_{AT,1}-1 \rfloor}(\Gamma_2^T)^{\varkappa'_{AT,1}}|m_{j.1}\rangle_2) \otimes ((H_2)^{\lfloor \varkappa'_{AT,0}-1 \rfloor}(\Gamma_2^T)^{\varkappa'_{AT,0}}|m_{j,0}\rangle_2) \end{aligned} \tag{55}$$

where $\varkappa'_{AT,0}$ and $\varkappa'_{AT,1}$ are her guess for $\varkappa_{AT,0}$ and $\varkappa_{AT,1}$ values.

By using $|\mu'_{AT}\rangle_4$, Eve constructs the operator:

$$U'_{\mu at} = I_4 - 2|\mu'_{AT}\rangle_4\langle\mu'_{AT}|_4 \tag{56}$$

She uses this operator to finish Grover’s iteration:

$$|K'_{AT}\rangle_4 = U'_{\mu at}\,|Z_{AT}\rangle_4 = U'_{\mu at}U_{AT}|\mu_{AT}\rangle_4 \tag{57}$$

In general case $|K'_{AT}\rangle_4 \neq |K_{AT}\rangle_4$. There are two alternative tactics she can implement, based on the way the quantum state $|K'_{AT}\rangle_4$ can be used:

1) To first measure the state and then use the measured state to construct the generalised Householder reflection.
2) To use it without being measured to construct generalised Householder reflection.

Here we will show the protocol’s security against each of those methods separately.

### 3.2.1. First attack strategy: Eve first measures the state $|K'_{AT}\rangle_4$

This subsection analyzes the attack consisting of successively measuring the state $|K'_{AT}\rangle_4$ in computational basis and use the result instead of $|K_{AT}\rangle_4$. In order to make the analysis of this attack clearer, we include a scheme of the protocol at the end of the subsubsection (Fig 7).

The equality $U_{\mu at}U_{\mu at} = I$ can be used to derive a formula that relates the moduli of $|K_{AT}\rangle_4$ and $|K'_{AT}\rangle_4$.

$$\begin{aligned} |K^M_{AT}\rangle_4 = ||K'_{AT}\rangle_4| = |U'_{\mu at}\,|Z_{AT}\rangle_4| &= |U'_{\mu at}\,(U_{\mu at}U_{\mu at})|Z_{AT}\rangle_4| \\ &= |U'_{\mu at}U_{\mu at}|K_{AT}\rangle_4| \end{aligned} \tag{58}$$

Let the probability that Eve obtains the module of the key between Alice and Tim is $P^M_{AT}(\aleph_{AT}, \aleph'_{AT})$, it can be written as:

$$P^M_{AT}(\aleph_{AT}, \aleph'_{AT}) = |\langle K_{AT}|K^M_{AT}\rangle_4|^2 = |\langle K_{AT}|_4|U'_{\mu at}U_{\mu at}|K_{AT}\rangle_4||^2 \tag{59}$$

After substituting in Eq. (59) equations (54), (55), (50), (56) and performing some analytical calculations, the following result is obtained for $P_{AT}(\aleph_{AT}, \aleph'_{AT})$:

$$\begin{aligned} P^M_{AT}(\aleph_{AT}, \aleph'_{AT}) &= |\langle\mu'_{j,1}|\mu_{j,1}\rangle_2|^2|\langle\mu'_{j,0}|\mu_{j,0}\rangle|^2 \\ &= 0.5^{|\varkappa_{AT,1}-\varkappa'_{AT,1}|+|\varkappa_{AT,0}-\varkappa'_{AT,0}|} \end{aligned} \tag{60}$$

The result is similar to the one for the secret sharing protocol from [45]. Each mistaken basis decreases the probability by factor of two. Let $N^M_{AT}(\aleph_{AT}, \aleph'_{AT})$ be the number of combinations that have probability $P^M_{AT}(\aleph_{AT}, \aleph'_{AT})$, where the exact values can be seen in the *Table.2*.

| № | Condition | $P_{AT}^{M}(\aleph_{AT}, \aleph'_{AT})$ | $N_{AT}^{M}(\aleph_{AT}, \aleph'_{AT})$ |
|---|---|---|---|
| 0 | $\varkappa'_{AT,1} = \varkappa_{AT,1}$ and $\varkappa'_{AT,0} = \varkappa_{AT,0}$ | 1 | 256 |
| 1 | $\varkappa'_{AT,1} = \varkappa_{AT,1}$ and $\varkappa'_{AT,0} \neq \varkappa_{AT,0}$ | 0.5 | 256 |
| 2 | $\varkappa'_{AT,1} \neq \varkappa_{AT,1}$ and $\varkappa'_{AT,0} = \varkappa_{AT,0}$ | 0.5 | 256 |
| 3 | $\varkappa'_{AT,1} \neq \varkappa_{AT,1}$ and $\varkappa'_{AT,0} \neq \varkappa_{AT,0}$ | 0.25 | 256 |

*Table.2.Probability that Eve will successfully steal the key between Alice and Tim.*

As a result, the overall probability $\mathcal{P}_{AT}^{M}$ for Eve to find one chunk of the key is:

$$\mathcal{P}_{AT}^{M} = \sum \frac{P_{AT}^{M}(\aleph_{AT}, \aleph'_{AT}) N_{AT}^{M}(\aleph_{AT}, \aleph'_{AT})}{1024} = 0.5625 \tag{61}$$

In this case for Eve is preferable to finish the protocol. By completing the key, she will obtain the chunk with probability approximately $\mathcal{P}_{AT}^{M} = 0.5625$ (compared to probability $\mathcal{P}_{AT}^{G} = 0.25$ if she tries to random guess the key).

Next, Eve impersonates Alice in front of Tim. First, she changes the integer M announced by Alice on the public board, with the integer E. Next, Eve converts E into binary and divides it into two-bit chunks.

$$E \rightarrow E_{(2)} \rightarrow \{E_1, E_2, \ldots, E_D\} \tag{62}$$

Next steps Eve applies to each chunk $\mathrm{E}_j$.

She uses her guessed key $\aleph'_{AT}$ and $\mathrm{E}_j$ to construct the quantum state:

$$\begin{aligned} &|\epsilon'_j\rangle_4 = ((H_2^{\lfloor \varkappa'_{AT,1}-1 \rfloor} \Gamma_2^{\varkappa'_{AT,1}}) \otimes (H_2^{\lfloor \varkappa'_{AT,0}-1 \rfloor} \Gamma_2^{\varkappa'_{AT,0}}))|E_j\rangle_4 = \\ &(H_2^{\lfloor \varkappa'_{AT,1}-1 \rfloor} \Gamma_2^{\varkappa'_{AT,1}} |e_{j.1}\rangle_2) \otimes (H_2^{\lfloor \varkappa'_{AT,0}-1 \rfloor} \Gamma_2^{\varkappa'_{AT,0}} |e_{j,0}\rangle_2) \end{aligned} \tag{63}$$

Eve uses the key $|K_{AT}^{M}\rangle_4$, obtained after measuring the state that she receives during the communication with Alice, to construct the operator $U_{AT}^{M}$. Let Eve had measured the following key in computational basis:

$$|K_{AT}^{M}\rangle = \sum_{l=0}^{3} |\langle l|K'_{AT}\rangle_4| \, |l\rangle_4 \tag{64}$$

The probability to obtain each of the components $|l\rangle_4$ as a result of the measurement is $|\langle l|K'_{AT}\rangle_4|^2$. The corresponding probability amplitudes $|\langle l|K'_{AT}\rangle_4|$ in the equation are:

The first component is:

$$
\begin{aligned}
&\langle 0|K_{AT}^{M}\rangle_4 \\
&= |-\frac{1}{4}(-1)^{k_{AT,0}m_{j,0}+k_{AT,1}m_{j,1}} i^{-\varkappa'_{AT,0}-k_{AT,1}(\varkappa_{AT,0}+\varkappa'_{AT,0})-\varkappa'_{AT,1}-k_{AT,0}(\varkappa_{AT,1}+\varkappa'_{AT,1})} \\
&\quad (2i^{k_{AT,1}\varkappa_{AT,0}+k_{AT,0}\varkappa_{AT,1}+\varkappa'_{AT,0}+\varkappa'_{AT,1}} + i^{\varkappa_{AT,0}+\varkappa_{AT,1}+k_{AT,1}\varkappa'_{AT,0}+k_{AT,0}\varkappa'_{AT,1}} \\
&\qquad + i^{\varkappa_{AT,1}+\varkappa'_{AT,0}+k_{AT,1}\varkappa'_{AT,0}+k_{AT,0}\varkappa'_{AT,1}} \\
&\qquad + i^{\varkappa_{AT,0}+k_{AT,1}\varkappa'_{AT,0}+\varkappa'_{AT,1}+k_{AT,0}\varkappa'_{AT,1}} \\
&\qquad + 3i^{\varkappa'_{AT,0}+k_{AT,1}\varkappa'_{AT,0}+\varkappa'_{AT,1}+k_{AT,0}\varkappa'_{AT,1}}) + k_{AT,0}k_{AT,1}|
\end{aligned}
\tag{65}
$$

Second component is:

$$
\begin{aligned}
&\langle 1|K_{AT}^{M}\rangle_4 \\
&= |k_{AT,0} - k_{AT,0}k_{AT,1} \\
&-\frac{1}{4}(-1)^{k_{AT,0}m_{j,0}+k_{AT,1}m_{j,1}} i^{-\varkappa'_{AT,0}-k_{AT,1}(\varkappa_{AT,0}+\varkappa'_{AT,0})-k_{AT,0}(\varkappa_{AT,1}+\varkappa'_{AT,1})} \\
&\qquad (2i^{k_{AT,1}\varkappa_{AT,0}+k_{AT,0}\varkappa_{AT,1}+\varkappa'_{AT,0}+\varkappa'_{AT,1}} \\
&\qquad + i^{\varkappa_{AT,0}+\varkappa_{AT,1}+k_{AT,1}\varkappa'_{AT,0}+k_{AT,0}\varkappa'_{AT,1}} \\
&\qquad + 3i^{\varkappa_{AT,1}+\varkappa'_{AT,0}+k_{AT,1}\varkappa'_{AT,0}+k_{AT,0}\varkappa'_{AT,1}} \\
&\qquad + i^{\varkappa_{AT,0}+k_{AT,1}\varkappa'_{AT,0}+\varkappa'_{AT,1}+k_{AT,0}\varkappa'_{AT,1}} \\
&\qquad + i^{\varkappa'_{AT,0}+k_{AT,1}\varkappa'_{AT,0}+\varkappa'_{AT,1}+k_{AT,0}\varkappa'_{AT,1}})(-1+2m_{j,1})|
\end{aligned}
\tag{66}
$$

Third component is:

$$
\begin{aligned}
\langle 2|K_{AT}^{M}\rangle_4 = {}& |k_{AT,1} - k_{AT,0}k_{AT,1} \\
&-\frac{1}{4}(-1)^{k_{AT,0}m_{j,0}+k_{AT,1}m_{j,1}} i^{-k_{AT,1}(\varkappa_{AT,1}+\varkappa_{AT,1})-\varkappa'_{AT,1}-\varkappa_{AT,0}(\varkappa_{AT,1}+\varkappa'_{AT,1})} \\
&(2i^{k_{AT,1}\varkappa_{AT,0}+k_{AT,0}\varkappa_{AT,1}+\varkappa'_{AT,0}+\varkappa'_{AT,1}} \\
&+ i^{\varkappa_{AT,0}+\varkappa_{AT,1}+k_{AT,1}\varkappa'_{AT,0}+k_{AT,0}\varkappa'_{AT,1}} \\
&+ i^{\varkappa_{AT,0}+\varkappa'_{AT,1}+k_{AT,1}\varkappa'_{AT,0}+k_{AT,0}\varkappa'_{AT,1}} \\
&+ 3i^{\varkappa_{AT,0}+k_{AT,1}\varkappa'_{AT,0}+\varkappa'_{AT,1}+k_{AT,0}\varkappa'_{AT,1}} \\
&+ i^{\varkappa'_{AT,0}+k_{AT,1}\varkappa'_{AT,0}+\varkappa'_{AT,1}+k_{AT,0}\varkappa'_{AT,1}})(-1+2m_{j,0})|
\end{aligned}
\tag{67}
$$

The last component is:

$$
\begin{aligned}
\langle 3|K_{AT}^{M}\rangle_4 = {}& |(-1+k_{AT,0})(-1+k_{AT,1}) \\
&-\frac{1}{2}(-1)^{k_{AT,0}m_{j,0}+k_{AT,1}m_{j,1}} i^{\varkappa_{AT,0}-k_{AT,1}\varkappa_{AT,0}+\varkappa_{AT,1}-k_{AT,0}\varkappa_{AT,1}} \\
&(-1+2m_{j,0})(-1+2m_{j,1}) \\
&-\frac{1}{4}(-1)^{k_{AT,0}m_{j,0}+k_{AT,1}m_{j,1}} i^{-k_{AT,1}(\varkappa_{AT,0}+\varkappa'_{AT,0})-k_{AT,0}(\varkappa'_{AT,0}+\varkappa'_{AT,1})} \\
&(2i^{k_{AT,1}\varkappa_{AT,0}+k_{AT,0}\varkappa_{AT,1}+\varkappa'_{AT,0}+\varkappa'_{AT,1}} \\
&+ i^{\varkappa_{AT,0}+\varkappa_{AT,1}+k_{AT,1}\varkappa'_{AT,0}+k_{AT,0}\varkappa'_{AT,1}} + \\
&i^{\varkappa_{AT,1}+\varkappa'_{AT,0}+k_{AT,1}\varkappa'_{AT,0}+k_{AT,0}\varkappa'_{AT,1}} \\
&+ i^{\varkappa_{AT,0}+k_{AT,1}\varkappa'_{AT,0}+\varkappa'_{AT,1}+k_{AT,0}\varkappa'_{AT,1}} + \\
&i^{\varkappa'_{AT,0}+k_{AT,1}\varkappa'_{AT,0}+\varkappa'_{AT,1}+k_{AT,0}\varkappa'_{AT,1}})(-1+2m_{j,0})(-1+2m_{j,1})|
\end{aligned}
\tag{68}
$$

It is important to note that when $|\langle K_{AT}|K_{AT}^{M}\rangle_4|^2 = 0.5$, the state $|K_{AT}^{M}\rangle_4$ is equal superposition of two states. Similarly, when $|\langle K_{AT}|K_{AT}^{M}\rangle_4|^2 = 0.25$, the state $|K_{AT}^{M}\rangle_4$ is equal superposition of four states.

In addition, we exclude in our considerations the case when $|E_j\rangle_4 = |M_j\rangle_4$, because it has no cryptographic significance

Let the outcome of Eve’s measurement be the pure state $|K_{AT}^{W}\rangle_4$. She then uses this state to construct the corresponding Householder reflection operator:

$$U_{AT}^{W} = I_4 - 2|K_{AT}^{W}\rangle_4\langle K_{AT}^{W}|_4 \tag{69}$$

Next, instead of the original state $|Z_{AT}\rangle_4$ that Alice is sending to Tim, Eve forges a new state $|Z_{ET}^{W}\rangle_4$ and sends it to Tim:

$$|Z_{ET}^{W}\rangle_4 = U_{AT}^{W}|{\epsilon'}_j\rangle_4 \tag{70}$$

If ${\aleph'}_{AT}$ basis is used to construct the Householder reflection ${U'}_{\epsilon at}$

$${U'}_{\epsilon at} = I_4 - 2|{\epsilon'}_j\rangle_4\langle {\epsilon'}_j|_4, \tag{71}$$

the state $|K_{AT}^{W}\rangle_4$ can be obtained by completing the Grover’s iteration:

$$|K_{AT}^{W}\rangle_4 = {U'}_{\epsilon at}U_{AT}^{W}|{\epsilon'}_j\rangle_4 \tag{72}$$

Tim however knows the real key $\aleph_{AT}$ and the forged message on the board E. He uses them to construct $U_{\epsilon at}$:

$$|{\epsilon'}_j\rangle_4 = (H_2^{\lfloor \varkappa_{AT,1}-1\rfloor}\Gamma_2^{\varkappa_{AT,1}}|e_{j.1}\rangle_2) \otimes (H_2^{\lfloor \varkappa_{AT,0}-1\rfloor}\Gamma_2^{\varkappa_{AT,0}}|e_{j,0}\rangle_2) \tag{73}$$

$$U_{\epsilon at} = I_4 - 2|\epsilon_j\rangle_4\langle \epsilon_j|_4 \tag{74}$$

At the verification phase, Tim completes the Grover’s iteration and checks the key after receiving the state prepared from Eve:

$$|K_{ET}^{W}\rangle_4 = U_{\epsilon at}\,|Z_{ET}^{W}\rangle_4 = U_{\epsilon at}U_{AT}^{W}|{\epsilon'}_j\rangle_4 \tag{75}$$

He compares the real key with the one used by Eve in the preparation of $|Z_{ET}^{W}\rangle_4$. The probability that Tim will obtain $|K_{AT}\rangle_4$ by measuring $|K_{AT}^{M}\rangle_4$ is:

$$P_{ET}^{M}(\aleph_{AT}, {\aleph'}_{AT}) = \sum_{l=0}^{3} |\langle K_{AT}|l\rangle_4|^2 |\langle K_{AT}|K_{ET}^{W}\rangle_4|^2 \tag{76}$$

The overall probability that Tim will obtain $|K_{AT}^{M}\rangle_4$ is the same as the one that Eve will successfully obtain $|K_{AT}^{M}\rangle_4$ during her communication with Allice. The analytical result for the probability Eve to deceive Tim, for any particular combinations of the parameters $K_{AT}$, $M_j$, $E_j$ , ${\aleph'}_{AT}$ and $\aleph_{AT}$, is the following:

$$\begin{aligned} P_{ET}^{M}(\aleph_{AT}, \aleph'_{AT}) &= |\langle \mu'_{j,1} | \mu_{j,1} \rangle_2|^2 |\langle \mu'_{j,0} | \mu_{j,0} \rangle|^2 \\ &= 0.5^{|\varkappa_{AT,1} - \varkappa'_{AT,1}| + |\varkappa_{AT,0} - \varkappa'_{AT,0}|} \end{aligned} \tag{77}$$

As a result, the overall probability that Eve will be able to forge successfully the chunk of Allice’s key, after measuring the state $|K_{AT}\rangle_4$ is:

$$\mathcal{P}_{ET}^{M} = 0.5625 = \mathcal{P}_{AT}^{M} \tag{78}$$

The scheme of the protocol with eavesdropper trying to perform disavowal and forgery attacks, by first measuring the state $|K'_{AT}\rangle_4$, can be seen on *Fig. 7*.

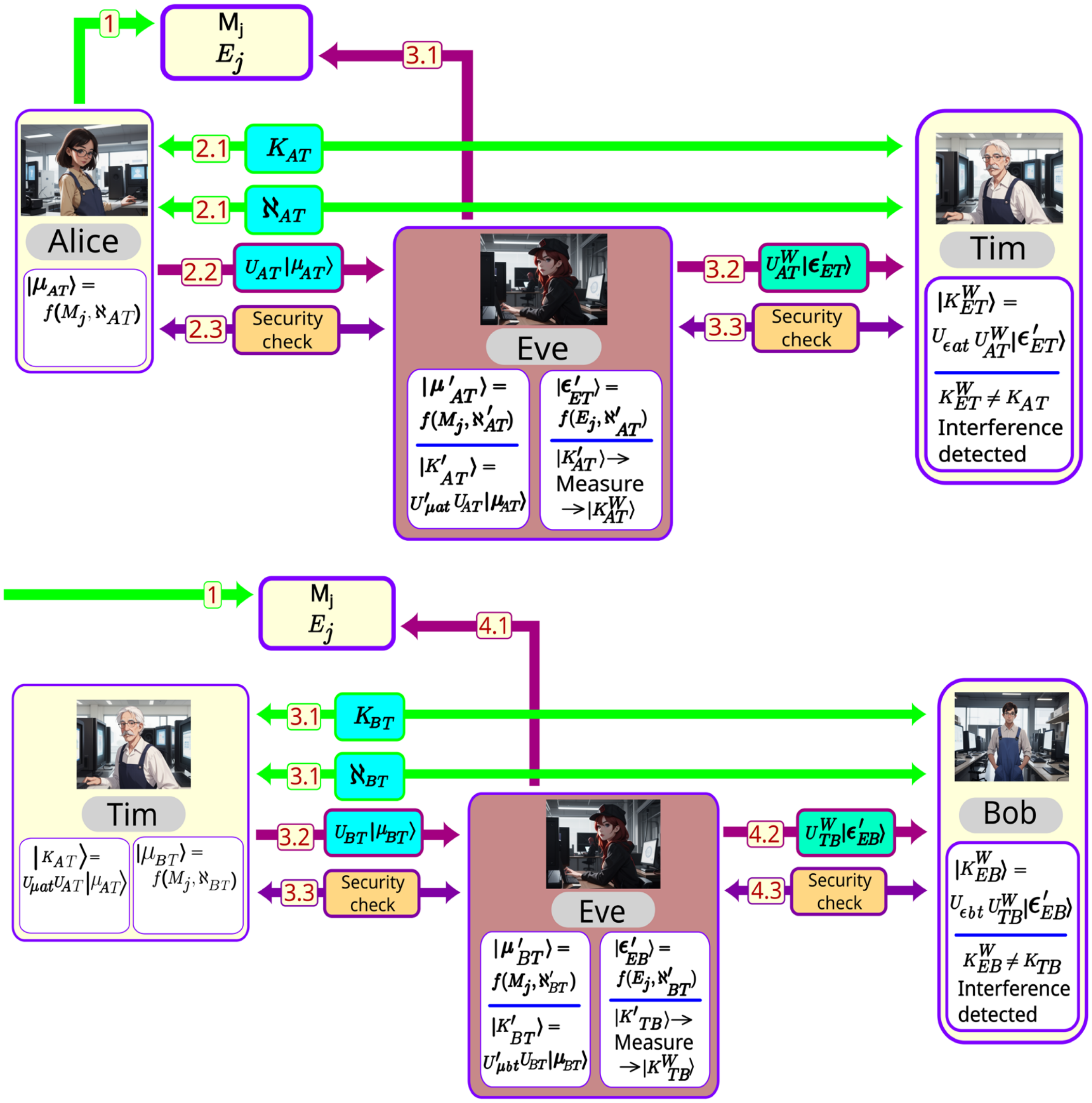

*Fig.7. First variant of Man-in-the-Middles attack against our QDS protocol based on Grover’s iteration. Eve uses the result of the measurement of the state $|K'_{AT}\rangle_4$. The top picture corresponds to forgery attack, and the bottom one - to disavowal attack.*

### 3.2.2. Second attack strategy: Eve uses the state $|K'_{AT}\rangle_4$ directly

In this subsubsection we analyze another possibility for attack. In order to make the analysis of the attack clearer, we include scheme of the protocol at the end of the subsubsection (*Fig.8*).

Let’s suppose that Eve can use the state $|\mathrm{K}'_{\mathrm{AT}}\rangle_4$ to construct Householder operator without measuring it. Let the corresponding Householder reflection is:

$$U'_{AT} = I_4 - 2|\mathrm{K}'_{\mathrm{AT}}\rangle_4 \langle \mathrm{K}'_{\mathrm{AT}}|_4 \tag{79}$$

Eve puts her message $E$ on the public board. She converts E into binary two-bit chunks by using her guessed $\aleph'_{AT}$ as is described in the previous section. Eve impersonates Alice in front of Tim. To forge the key she uses each chunk, together with the intercepted key state $|K'_{AT}\rangle_4$ to construct the state that she will send to Tim:

$$|Z'_{ET}\rangle_4 = U'_{AT}|\epsilon'_j\rangle_4 \tag{80}$$

In order to verify the signature, Tim completes the Grover’s iteration and compare obtained key with $K_{AT}$ that he and Alice construct through the secure QKD protocol. He uses $\aleph_{AT}$ to construct $U_{\epsilon at}$ and to use it on $|Z'_{ET}\rangle_4$. The state Tim measures is:

$$|K'_{ET}\rangle_4 = U_{\epsilon at}\,|Z'_{ET}\rangle_4 = U_{\epsilon at} U'_{AT}|\epsilon'_j\rangle_4 \tag{81}$$

He compares the real key with the one that Eve uses during the preparation of $|Z'_{ET}\rangle_4$. The probability that Tim will obtain Alice’s Key is:

$$P'_{ET} = |\langle K_{AT}|K'_{ET}\rangle_4|^2 = |\langle \mathrm{K}'_{\mathrm{AT}}|_4 U_{\epsilon at} U'_{AT}|\epsilon'_j\rangle_4|^2 \tag{82}$$

After some analytical calculations, the equation for $\mathcal{P}'_{ET}$ becomes:

$$
\begin{aligned}
&P'_{ET} \\
&= \langle K_{AT}|\epsilon'_j\rangle_4 - 2\langle K_{AT}|\mu_j\rangle_4\langle \mu_j|\epsilon'_j\rangle_4 + 4\langle \mu_j|K_{AT}\rangle_4\langle K_{AT}|\mu_j\rangle_4\langle K_{AT}|\epsilon'_j\rangle_4 \\
&+ 4\langle \mu_j|\mu'_j\rangle_4\langle K_{AT}|\mu_j\rangle_4\langle \mu'_j|\epsilon'_j\rangle_4 - 8\langle K_{AT}|\mu'_j\rangle_4\langle \mu_j|K_{AT}\rangle_4\langle K_{AT}|\mu_j\rangle_4\langle \mu'_j|\epsilon'_j\rangle_4 \\
&+ 4\langle K_{AT}|\mu_j\rangle_4\langle \mu_j|\epsilon'_j\rangle_4 - 8\langle K_{AT}|\mu_j\rangle_4\langle \mu_j|K_{AT}\rangle_4\langle K_{AT}|\epsilon'_j\rangle_4 \\
&- 8\langle K_{AT}|\mu_j\rangle_4\langle \mu_j|\mu'_j\rangle_4\langle \mu'_j|\epsilon'_j\rangle_4 + 16\langle K_{AT}|\mu_j\rangle_4\langle K_{AT}|\mu'_j\rangle\langle \mu_j|K_{AT}\rangle_4\langle \mu'_j|\epsilon'_j\rangle_4 \\
&+ 4\langle \mu'_j|\mu_j\rangle_4\langle K_{AT}|\mu'_j\rangle_4\langle \mu_j|\epsilon'_j\rangle_4 - 8\langle \mu'_j|\mu_j\rangle_4\langle \mu_j|K_{AT}\rangle_4\langle K_{AT}|\mu'_j\rangle_4\langle K_{AT}|\epsilon'_j\rangle_4 \\
&- 8\langle \mu'_j|\mu_j\rangle_4\langle \mu_j|\mu'_j\rangle_4\langle K_{AT}|\mu'_j\rangle_4\langle \mu'_j|\epsilon'_j\rangle_4 \\
&+ 16\langle \mu'_j|\mu_j\rangle_4\langle K_{AT}|\mu'_j\rangle_4\langle \mu_j|K_{AT}\rangle_4\langle K_{AT}|\mu'_j\rangle_4\langle \mu'_j|\epsilon'_j\rangle_4 \\
&- 8\langle \mu'_j|K_{AT}\rangle_4\langle K_{AT}|\mu_j\rangle_4\langle K_{AT}|\mu'_j\rangle_4\langle \mu_j|\epsilon'_j\rangle_4 \\
&+ 16\langle \mu'_j|K_{AT}\rangle_4\langle \mu_j|K_{AT}\rangle_4\langle K_{AT}|\mu_j\rangle_4\langle K_{AT}|\mu'_j\rangle_4\langle K_{AT}|\epsilon'_j\rangle_4 \\
&+ 16\langle \mu'_j|K_{AT}\rangle_4\langle K_{AT}|\mu_j\rangle_4\langle \mu_j|\mu'_j\rangle_4\langle K_{AT}|\mu'_j\rangle_4\langle \mu'_j|\epsilon'_j\rangle_4 \\
&- 32\langle \mu'_j|K_{AT}\rangle_4\langle K_{AT}|\mu_j\rangle_4{\langle K_{AT}|\mu'_j\rangle_4}^2\langle \mu_j|K_{AT}\rangle_4\langle \mu'_j|\epsilon'_j\rangle_4 - 2\langle K_{AT}|\epsilon_j\rangle_4\langle \epsilon_j|\epsilon'_j\rangle_4 \\
&+ 4\langle \epsilon_j|\mu_j\rangle_4\langle K_{AT}|\epsilon_j\rangle_4\langle \mu_j|\epsilon'_j\rangle_4 - 8\langle \mu_j|K_{AT}\rangle_4\langle \epsilon_j|\mu_j\rangle_4\langle K_{AT}|\epsilon_j\rangle_4\langle K_{AT}|\epsilon'_j\rangle_4 \\
&- 8\langle \mu_j|\mu'_j\rangle_4\langle \epsilon_j|\mu_j\rangle_4\langle K_{AT}|\epsilon_j\rangle_4\langle \mu'_j|\epsilon'_j\rangle_4 \\
&+ 16\langle K_{AT}|\mu'_j\rangle_4\langle \mu_j|K_{AT}\rangle_4\langle \epsilon_j|\mu_j\rangle_4\langle K_{AT}|\epsilon_j\rangle_4\langle \mu'_j|\epsilon'_j\rangle_4 \\
&- 8\langle K_{AT}|\mu_j\rangle_4\langle \epsilon_j|K_{AT}\rangle_4\langle K_{AT}|\epsilon_j\rangle_4\langle \mu_j|\epsilon'_j\rangle_4 \\
&+ 16\langle K_{AT}|\mu_j\rangle_4\langle \mu_j|K_{AT}\rangle_4\langle \epsilon_j|K_{AT}\rangle_4\langle K_{AT}|\epsilon_j\rangle_4\langle K_{AT}|\epsilon'_j\rangle_4 \\
&+ 16\langle K_{AT}|\mu_j\rangle_4\langle \mu_j|\mu'_j\rangle_4\langle \epsilon_j|K_{AT}\rangle_4\langle K_{AT}|\epsilon_j\rangle_4\langle \mu'_j|\epsilon'_j\rangle_4 \\
&- 32\langle K_{AT}|\mu_j\rangle_4\langle K_{AT}|\mu'_j\rangle\langle \mu_j|K_{AT}\rangle_4\langle \epsilon_j|K_{AT}\rangle\langle K_{AT}|\epsilon_j\rangle_4\langle \mu'_j|\epsilon'_j\rangle_4 \\
&- 8\langle \mu'_j|\mu_j\rangle_4\langle \epsilon_j|\mu'_j\rangle_4\langle K_{AT}|\epsilon_j\rangle_4\langle \mu_j|\epsilon'_j\rangle_4 \\
&+ 16\langle \mu'_j|\mu_j\rangle_4\langle \mu_j|K_{AT}\rangle_4\langle \epsilon_j|\mu'_j\rangle_4\langle K_{AT}|\epsilon_j\rangle_4\langle K_{AT}|\epsilon'_j\rangle_4 \\
&+ 16\langle \mu'_j|\mu_j\rangle_4\langle \mu_j|\mu'_j\rangle_4\langle \epsilon_j|\mu'_j\rangle_4\langle K_{AT}|\epsilon_j\rangle_4\langle \mu'_j|\epsilon'_j\rangle_4 \\
&- 32\langle \mu'_j|\mu_j\rangle_4\langle K_{AT}|\mu'_j\rangle_4\langle \mu_j|K_{AT}\rangle_4\langle \epsilon_j|\mu'_j\rangle_4\langle K_{AT}|\epsilon_j\rangle_4\langle \mu'_j|\epsilon'_j\rangle_4 \\
&+ 16\langle \mu'_j|K_{AT}\rangle_4\langle K_{AT}|\mu_j\rangle_4\langle \epsilon_j|\mu'_j\rangle_4\langle K_{AT}|\epsilon_j\rangle_4\langle \mu_j|\epsilon'_j\rangle_4 \\
&- 32\langle \mu'_j|K_{AT}\rangle_4\langle \mu_j|K_{AT}\rangle_4\langle K_{AT}|\mu_j\rangle_4\langle \epsilon_j|\mu'_j\rangle_4\langle K_{AT}|\epsilon_j\rangle_4\langle K_{AT}|\epsilon'_j\rangle_4 \\
&- 32\langle \mu'_j|K_{AT}\rangle_4\langle K_{AT}|\mu_j\rangle_4\langle \mu_j|\mu'_j\rangle_4\langle \epsilon_j|\mu'_j\rangle_4\langle K_{AT}|\epsilon_j\rangle_4\langle \mu'_j|\epsilon'_j\rangle_4 \\
&+ 64\langle \mu'_j|K_{AT}\rangle_4\langle K_{AT}|\mu_j\rangle_4\langle K_{AT}|\mu'_j\rangle_4\langle \mu_j|K_{AT}\rangle_4\langle \epsilon_j|\mu'_j\rangle_4\langle K_{AT}|\epsilon_j\rangle_4\langle \mu'_j|\epsilon'_j\rangle_4
\end{aligned}
\tag{83}
$$

In the trivial case when $\aleph_{AT} = \aleph'_{AT}$, Eve successfully forges the Alice’s key. Again, as in the previous attack, this gives 192 (of 1024 total) possible cases in which Eve obtains the solution with certainty. All other cases that lead to $P'_{ET} = 1$ have $P_{AT}^{M} = 0.5$. The only way to obtain $P'_{ET} = 0.5$ is by using $\aleph'_{AT}$ and $\aleph_{AT}$ that have no qubits in the same basis. Both states that resulting in $P'_{ET} = 0.25$ or $P'_{ET} = 0$ have $P_{AT}^{M} = 0.5$ or $P_{AT}^{M} = 0.25$.

*Table.3* gives the number of combinations of parameters ($K_{AT}$, $M_j$, $E_j$, $\aleph'_{AT}$ and $\aleph_{AT}$), denoted as $N'_{ET}$, with the same probability $P'_{ET}$ that Eve will successfully forge the Allice’s message on the public board. It also shows for how many combinations of those parameters $(N_{AT}^{M})$ she will obtain the key $|K_{AT}\rangle_4$ between Alice and Tim with certain probability $P_{AT}^{M}$.

| № | $P_{AT}^{M}$ | $N_{AT}^{M}$ | $P'_{ET}$ | $N'_{ET}$ |
|---|---|---|---|---|
| 1 | 1 | 192 | 1 | 320 |
| | 0.5 | 128 | | |
| 2 | 0.25 | 96 | 0.5 | 96 |
| 3 | 0.5 | 256 | 0 | 352 |
| | 0.25 | 96 | | |

*Table.3. Number of ways $N'_{ET}$ the probability $P'_{ET}$ can be obtained and the distribution of $N_{AT}^{M}$ and $P_{AT}^{M}$.for those cases.*

As a result, the overall probability that Eve will be able to forge successfully the chunk of Allice’s key, after measuring the state $|K'_{ET}\rangle_4$ is $\mathcal{P}'_{ET}$:

$$\mathcal{P}'_{ET} = \sum \frac{P'_{ET}(\aleph_{AT}, \aleph'_{AT}, K_{AT}, M_j, E_j) N'_{ET}(\aleph_{AT}, \aleph'_{AT}, K_{AT}, M_j, E_j)}{768} \cong 0.479 \tag{84}$$

The scheme of the protocol with eavesdropper that is trying to perform disavowal and forgery attacks can be seen on *Fig.8*.

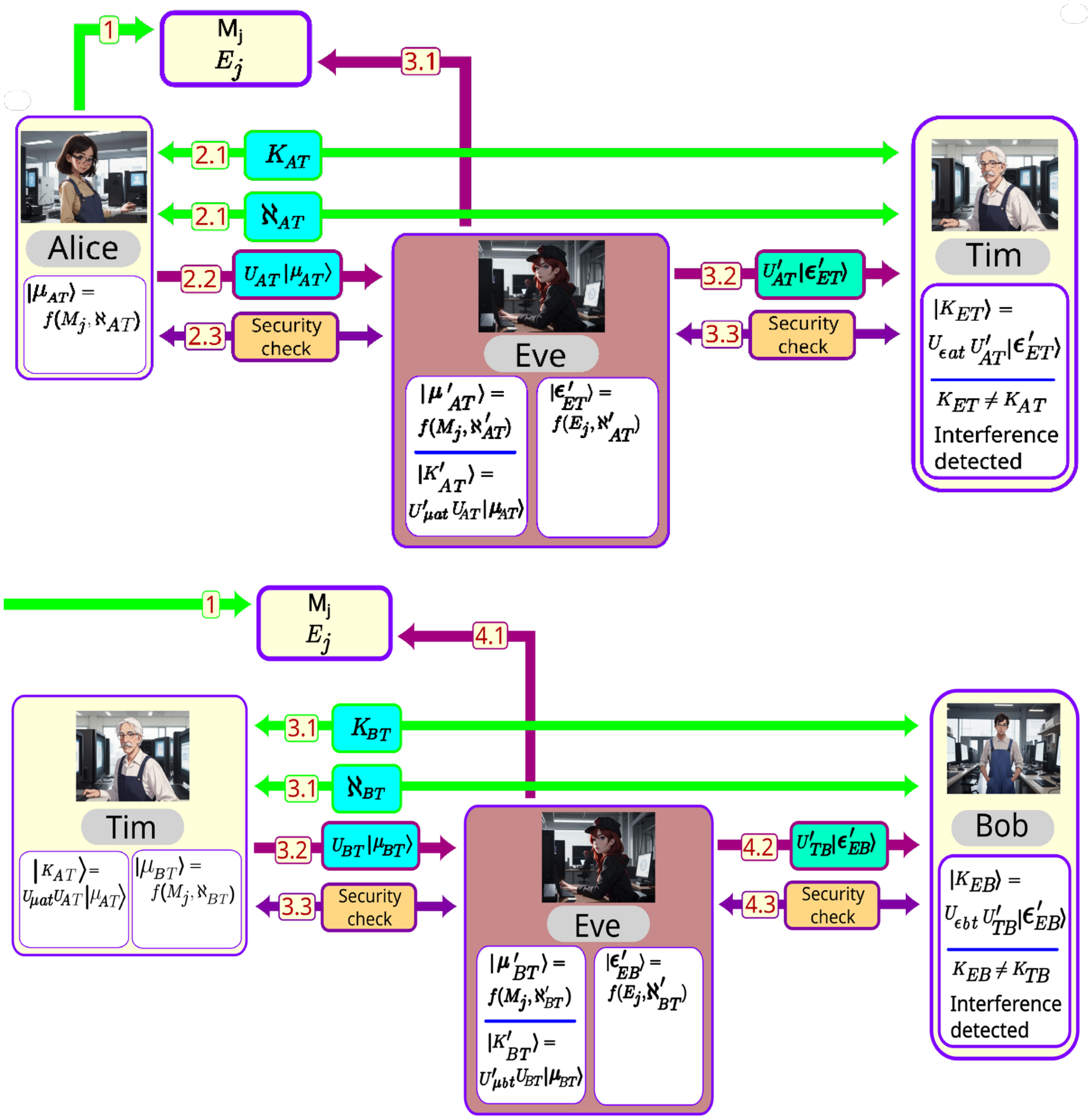

*Fig.8. Second variant of Man-in-the-Middles attack against our QDS protocol. Eve uses the state* $|K'_{AT}\rangle_4$ *without measuring it first. The top picture corresponds to forgery attack, and the bottom one - to disavowal attack.*

### 3.2.3. Comparison between both attacks and remarks

Let the probability Eve to randomly guess the initial state $K_{AT}$ and successfully forge the message is $\mathcal{P}_{ET}^{G}$. Then we can compare the results of both attacks studied here with the random guessing:

$$0.25 = \mathcal{P}_{ET}^{G} < \mathcal{P}'_{ET} < \mathcal{P}_{ET}^{M} = 0.5625 \tag{85}$$

We see that for Eve it is preferable to finish the protocol by first measuring the state $|K_{AT}\rangle_4$ and use the measured state to finish the protocol. By completing the key, she will obtain the chunk with probability approximately $\mathcal{P}_{AT}^{M} = 0.5625$ (compared to probability $\mathcal{P}_{AT}^{G} = 0.25$ if she tries to random guess the key).

For long message Tim will notice that $K_{AT}$ is different and will terminate the protocol. Even more, if he notices that the key is correct in approximately 50% of times, he will be sure that there has been an eavesdropper during the communication.

If the key consists of $D$ chunks, the probability for Eve to obtain the whole key is $(P_S)^D$. If the massage (and the key) are sufficiently long, the probability that Eve receives the correct key is negligibly small. As an example, if the key consists of 10 chunks, the probability for Eve to guess the key correctly is $P_S \approx 0.003$.

Exactly the same result is obtained if Eve, tries to intercept the communication between Tim and Bob. In this case, after comparison between the key used in $|Z'_B\rangle_4$ and the real key, Bob will conclude that they are different and will terminate the protocol.

## 4. Conclusion:

An arbitrated quantum digital signature protocol based on Grover's iteration has previously been introduced. However, it has been shown that it is vulnerable to disavowal and forgery attacks, which compromise its security. In this work we propose a new quantum digital signature protocol based on the Grover’s iteration and quantum secret sharing protocol. We show that our protocol is protected against the attacks that break the security of the previous one. In addition, show that the protocol is secured even if the forger can use the intercepted quantum state without measuring it first. The additional security of our protocol is due to usage of mutually unbiased bases, as core subroutine. However, compared to the previous protocol, our requires two times longer key.

## 5. Acknowledgments

The work on this paper was supported by the Bulgarian National Science Fund under Grant KP-06-N08/3 / 18.11.2026

## 6. Declarations

ˆ This work is made with financial support of Bulgarian National Science Fund under Grant KP-06-N08/3 / 18.11.2026

ˆ Both authors declare that there are no conflicts of interest.

ˆ AI was used for generation of elements in the following figures: Fig.4, Fig.5, Fig.6, *Fig.7* and Fig.8. It was used only for generation of pictures for the participants (Alice, Bob, Eve and Tim) in the cryptographic protocols. The free online image generator used is TensorArt [47].